*Article*

# Enrichment of the HEPscore Benchmark by Energy Consumption Assessment

**Taras V. Panchenko * and Nikita D. Piatygorskiy**

Faculty of Computer Science and Cybernetics, Taras Shevchenko National University of Kyiv, 64/13, Volodymyrska Street, 01601 Kyiv, Ukraine; n_piatygorskiy@knu.ua

* Correspondence: taras.panchenko@knu.ua

**Abstract**

The HEPscore benchmark, widely used for evaluating computational performance in high-energy physics, has been identified as requiring energy consumption metrics to address the increasing importance of energy efficiency in large-scale computing infrastructures. This study introduces an energy measurement extension for HEPscore, designed to operate across diverse hardware platforms without requiring administrative privileges or physical modifications. The extension utilizes the Running Average Power Limit (RAPL) interface available in modern processors and dynamically selects the most suitable measurement method based on system capabilities. When RAPL access is unavailable, the system automatically switches to alternative measurement approaches. To validate the accuracy of the software-based measurements, external hardware monitoring devices were used to collect reference data directly from the power supply circuit. Obtained results demonstrate a significant correlation across multiple test platforms running standard HEP workloads. The developed extension integrates energy consumption data into standard HEPscore reports, enabling the calculation of energy efficiency metrics such as HEPscore/Watt. This implementation meets the requirements of the HEPiX Benchmarking Working Group, providing a reliable and portable solution for quantifying energy efficiency alongside computational performance. The proposed method supports informed decision making in resource planning and hardware acquisition for HEP computing environments.

## 1. Introduction

The HEPiX (High Energy Physics Unix Interest Group) Benchmarking Working Group has developed HEPscore [1], a framework for testing computational server performance using high-energy physics (HEP) applications. HEPscore manages containerized benchmark execution, collecting system information and performance scores that serve as key performance indicators for the Worldwide LHC Computing Grid (WLCG) community. It is actively used for resource planning, equipment procurement, resource allocation, and accounting across the diverse computing infrastructure supporting high-energy physics research.

While HEPscore addresses performance measurement requirements, the scientific community faces growing responsibility regarding energy consumption and carbon footprint [2]. This concern is particularly relevant as computing facilities across different countries have various acquisition and operational cost structures, complicating resource sharing agreements among experimental collaborations [3]. The issue of the power consumption and environmental impact of computing resources has become a critical area of interest, directly affecting the operational costs and sustainability of large-scale computing infrastructures.

Recent research has introduced the HEPscore/Watt metric as a way to quantify energy efficiency in HEP computing [2]. This metric represents the number of events processed per unit of energy, expressed as events/Joule, since HEPscore is directly proportional to the number of processed events per second [4]. The inclusion of power measurements during HEPscore benchmark execution adds an important dimension to hardware characterization for WLCG, with researchers advocating for using HEPscore/Watt as a key performance indicator when acquiring new hardware [4].

Studies have demonstrated that ARM processors offer superior energy efficiency for HEP workloads compared to x86 servers [3,4], while frequency throttling provides additional power consumption reductions [4]. These findings reveal significant potential for maximizing HEPscore/Watt through hardware selection and configuration adjustments.

Energy efficiency considerations extend beyond immediate operational concerns. Research on data center energy and carbon performance indicates that extending hardware lifecycle beyond optimal replacement periods can be financially and environmentally counterproductive [5]. Retaining outdated hardware often leads to significant hidden energy and emissions costs compared to hardware replacement [5]. By addressing these factors, operational costs related to energy purchases and environmental emissions can be reduced while simultaneously increasing research productivity [5].

HEPscore is part of the broader HEP Benchmarks project that includes additional tools for high-energy physics computing [1]. The HEP Benchmark Suite functions as a lightweight Python 3 orchestrator for running HEPscore and non-HEP benchmarks (HS06, SPEC2017, DB12) [1,6], incorporating plugins to collect additional metrics such as machine load, power consumption, and memory usage [2,7,8]. Results from benchmark runs and plugin measurements can be published to dedicated databases for analysis and comparison [2].

For power consumption assessment, current implementations rely on utilities such as IPMItools [4]. In validation studies, IPMI power measurements were verified against external power meters connected between servers and power sources, confirming their accuracy [4]. However, this approach presents significant limitations for widespread deployment. The IPMItools utility requires administrative privileges, which prevents automatic power measurements on grid computing resources [2,7]. As noted in the documentation, “due to the permissions needed for ipmitools, power measurements cannot be automatically performed on the grid” [2].

This limitation is particularly problematic considering that WLCG and HPC sites encompass diverse computing environments including both bare-metal servers and large virtual machines [1]. The HEP Benchmark Suite was designed with adaptability for both Grid and HPC facilities, with potential for expansion into heterogeneous environments [9]. However, the requirement for administrative privileges to access power measurement capabilities restricts the comprehensive energy efficiency assessment across this heterogeneous infrastructure.

The need for an alternative energy measurement approach that is hardware-independent becomes evident when examining recent advances in energy monitoring technologies. Intel’s Running Average Power Limit (RAPL) interface, introduced in the Sandy

Bridge architecture and refined in subsequent generations, offers a potential solution for HPC environments [10]. RAPL provides fine-grained power and energy measurements across multiple CPU domains, with Haswell and later generations offering improved measurement granularity compared to previous implementations [11,12]. Before RAPL, energy estimation relied solely on performance monitoring counters, whereas newer implementations incorporate actual hardware sensors through embedded voltage regulators [11].

Despite its advantages, RAPL has significant limitations for deployment in distributed computing environments. It is available only on Intel and AMD processors [10] and measurements are affected by environmental factors including temperature, cross-core thermal exchange, and system power management [10]. Recent studies have identified additional concerns, including measurement inaccuracies in low-power scenarios on newer Intel processors [13], intentionally introduced jitter as a security measure, and inconsistent implementation on AMD processors [14]. Moreover, virtualization environments common in grid computing typically restrict direct hardware access, limiting RAPL’s applicability, though recent kernel implementations provide mechanisms for unprivileged access.

The main aim of this work is to develop and implement a user-level energy measurement capability integrated directly into the HEPscore application. This implementation addresses the critical need for energy consumption measurement across the heterogeneous WLCG computing infrastructure while maintaining compatibility with HEPscore’s requirements for simplicity of installation and use. The novelty of the work is the development of an automatic selection algorithm that adapts to available measurement interfaces without requiring administrative privileges, enabling energy monitoring across the diverse computing environments that comprise the WLCG infrastructure.

Our approach utilizes system-provided energy interfaces when available on supported hardware. We validate this approach against external hardware measurements to establish accuracy and reliability. The implementation integrates directly with the HEPscore application, providing energy consumption data during benchmark execution.

The principal conclusions from this work include: (1) confirmation that user-level energy monitoring provides accurate measurements; (2) a demonstration of full integration with the HEPscore application; and (3) a validation of the approach through comparison with external power measurement hardware. The architecture allows for future expansion to support alternative measurement methods such as performance monitoring counter-based energy models [11] or IPMI-based monitoring [4] on systems where RAPL is unavailable.

This research directly supports the WLCG community’s need for energy efficiency metrics across its distributed infrastructure by removing hardware compatibility barriers to energy measurement. The implementation enables energy consumption tracking during benchmark execution, supporting operational cost optimization and sustainability initiatives within the high-energy physics computing community.

## 2. Materials and Methods

The object of this research is the software methods for measuring the energy consumption of computing systems during the execution of the HEPscore benchmark without requiring administrative privileges.

The research hypothesis states that software-based energy measurement methods, particularly those based on RAPL (Running Average Power Limit) technology, can provide sufficiently accurate relative measurements of computing systems’ energy consumption without requiring administrative privileges or specialized hardware. This approach enables energy efficiency measurements in the distributed WLCG environment with limited access rights.

The study adopted the following assumptions:

1. the primary sources of energy consumption during HEP tasks are the processor (CPU) and RAM, and therefore RAPL metrics measuring these components are representative for evaluating the system’s overall energy consumption;
2. the ratio of processor energy consumption to total system energy consumption remains relatively stable for typical HEPscore workloads, allowing for the use of a conversion coefficient to estimate total energy consumption;
3. all necessary software components for the measurement methods are already installed in the target system.

Accepted simplifications include:

1. environmental temperature effects on system energy consumption are not considered;
2. voltage fluctuations in the electrical network that may affect external measurements are not accounted for;
3. the energy consumption of additional system components such as network adapters and disks during their active use during benchmark execution is not considered;
4. the research was conducted on a single hardware platform, limiting the generalizability of results across all types of computing systems.

## *2.1. Hardware and Software Setup*

For the experimental validation of the proposed measurement method, we used an HP laptop with an Intel Core i7-8565U @ 1.80 GHz processor and 16 GB RAM running Ubuntu 20.04. This platform was selected as an accessible representative of modern computing systems with RAPL support. All benchmarks were executed using their standard container configurations without custom compiler optimizations, ensuring consistency with the standard HEPscore deployment used across WLCG sites.

The test system operated under default power management configuration with the Intel pstate driver in active mode using the “powersave” governor with balance_performance energy preference. The processor frequency scaling was enabled with a range from 400 MHz to 4.6 GHz, and turbo boost was active. The RAPL power limits were configured at 200 W for the long-term constraint (PL1) with a 28 s time window. These settings represent typical default configurations for Intel mobile processors and were maintained throughout testing to reflect real-world deployment conditions across diverse WLCG environments.

The study employed two primary methods of energy consumption measurement: an external physical meter based on PZEM-004 (reference method) and software methods based on RAPL integrated into HEPscore. Table 1 presents a comparison of these methods’ characteristics.

**Table 1.** Comparison of Energy Measurement Methods.

| Characteristic | PZEM (External Meter) | RAPL (Software Solution) |
| --- | --- | --- |
| Measurement Point | Server/PC level | Processor level |
| Required Privileges | Physical access | Regular user |
| Scalability | Limited | High |
| Measurement Accuracy | Reference | Requires validation |
| Components Measured | Total consumption | CPU, DRAM |

Figure 1 shows the measurement system architecture used in this study. The external PZEM-004 measurement device is connected to the power supply line between the wall outlet and the computer system under test. This configuration allows for the direct measurement of the total power consumption of the entire system. The Arduino UNO serves as a data acquisition interface, collecting measurements from the PZEM-004 module and transmitting them to the computer through a USB connection. The computer simultaneously runs the HEPscore benchmark and the RAPL-based measurement software, enabling concurrent data collection from both measurement methods for comparative analysis.

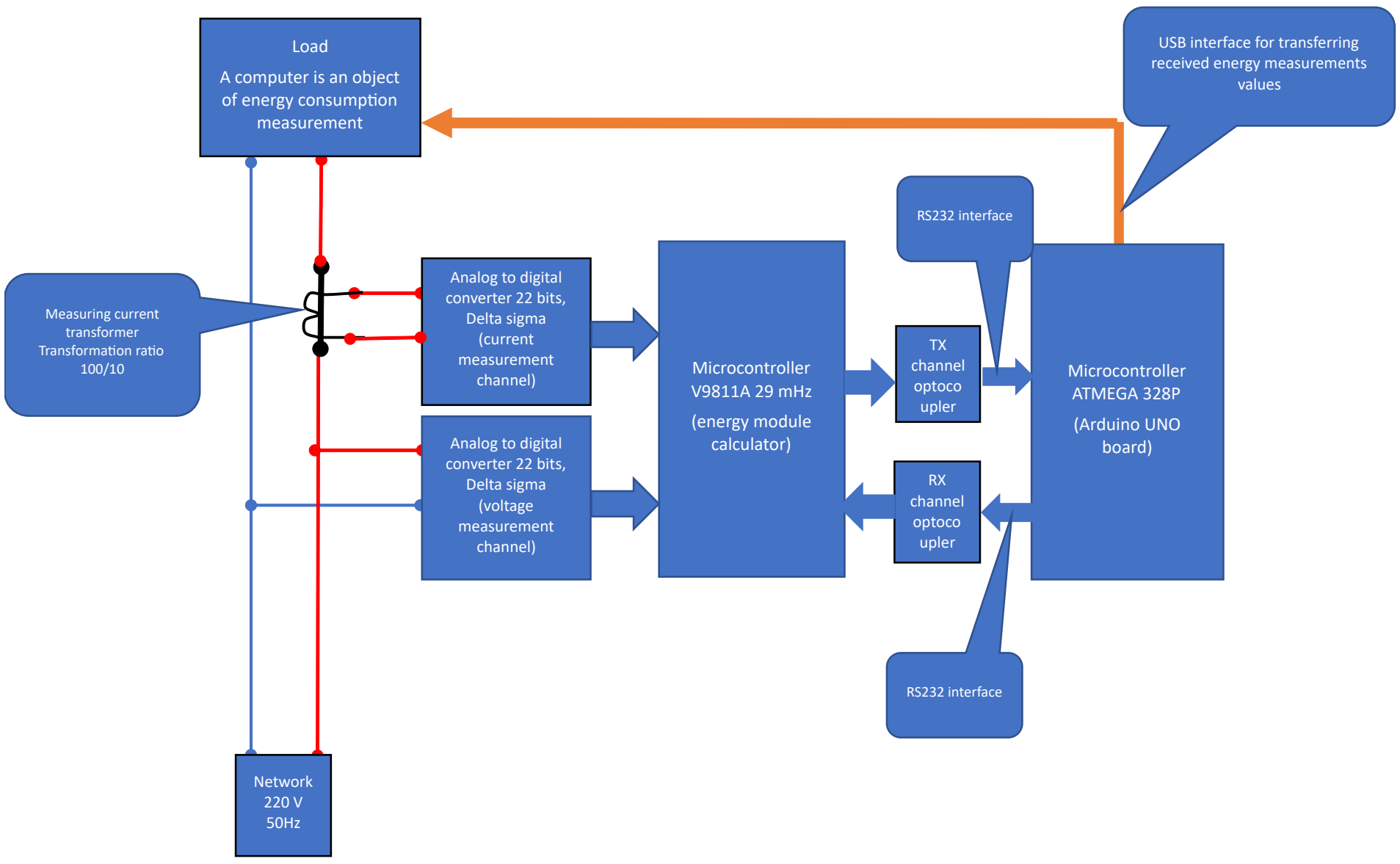

**Figure 1.** Measurement system architecture diagram.

The software components include the HEPscore benchmark suite, modified to incorporate energy measurement capabilities, and custom Python modules for accessing RAPL data and processing PZEM-004 measurements. Data collection occurs at one-second intervals from both measurement sources to ensure the temporal alignment of the measurements for accurate comparison.

### *2.2. Reference Measurement System*

For reference energy consumption measurements, we developed a system based on the PZEM-004 module that measures electrical network parameters, including power consumption and energy.

The system consists of the following components:

- PZEM-004 module with built-in V9811A (29 MHz) microcontroller for computing energy parameters;
- Two 22-bit delta-sigma ADCs for voltage and current measurement;
- Current transformer with 100/10 conversion ratio;
- Arduino UNO board for data collection and transmission;
- Optocouplers for UART interface galvanic isolation;
- USB interface for computer connection.

The external meter’s operating principle: the current transformer converts load current into a proportional signal processed by the ADC. The PZEM-004 module also measures supply voltage. The V9811A microcontroller calculates instantaneous power and accumulated energy. Data are transmitted through the UART interface and optocoupler isolation to the Arduino UNO, which sends the data via USB to a computer for further analysis. This method provides reference measurements of the system's total energy consumption.

### *2.3. Software Implementation*

For integration with HEPscore, we developed three software methods for measuring energy consumption that use different interfaces to access RAPL data:

1. MSR method—uses direct access to Model-Specific Registers (MSR) of the processor to obtain energy consumption data. This method requires administrative privileges (root access) but provides the most accurate data directly from hardware counters;
2. Powercap method—uses the Linux powercap interface, which provides access to RAPL data through the virtual file system (powercap). This method does not require administrative privileges but may need appropriate system configurations;
3. Perf method—uses the Linux perf software interface to access the energy-pkg counter via /sys/bus/event_source/devices/power/events/. This method also does not require administrative privileges under certain system configurations and allows for obtaining processor energy consumption data.

The developed system automatically determines the availability of each method and selects the most accurate one available in the current environment. The implementation of these methods is organized in separate Python modules:

- msr_power.py: Implements direct MSR access;
- pcap_power.py: Implements the powercap interface approach;
- perf_power.py: Implements the perf events interface approach.

These modules are managed by an EnergyMeasurement class that provides a unified interface for HEPscore integration. The class automatically selects the most appropriate measurement method based on availability and user preferences. The complete implementation is available in a public repository [12], which contains all the source code for the energy measurement modules and their integration with HEPscore.

The energy measurement system was designed with extensibility and adaptability as core principles. Figure 2 illustrates the class architecture of the implementation, highlighting the modular approach that enables the automatic selection of the most suitable measurement method for a given environment.

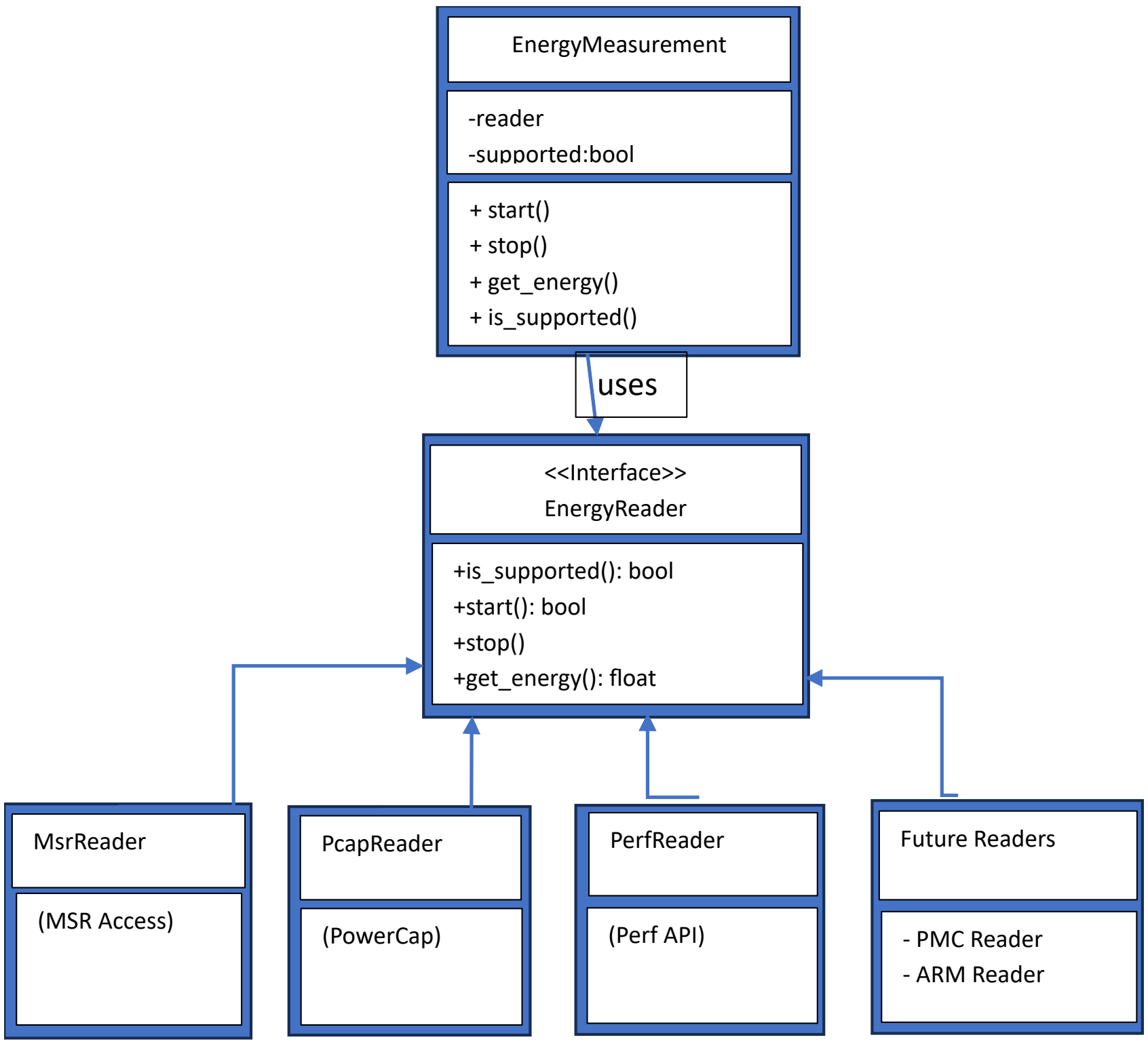

**Figure 2.** Class diagram of the energy measurement system architecture with existing and future measurement methods.

The architecture follows a provider pattern with three key components:

4. **EnergyMeasurement**: The main class that encapsulates energy measurement functionality and provides a unified interface to HEPscore. It automatically selects the most appropriate available measurement method from the implemented readers;
5. **EnergyReader Interface**: Defines the common interface implemented by all energy measurement methods, enabling the seamless addition of new measurement approaches without modifying the core system.
6. **Method-Specific Implementations**:
   - MsrReader: Direct access to Model-Specific Registers (MSR) for highest accuracy (requires root)
   - PcapReader: Uses Linux powercap interface for unprivileged energy measurement
   - PerfReader: Leverages Linux perf events interface for energy data
   - Future Readers: Placeholders for additional measurement methods that can be implemented, such as Performance Monitoring Counter (PMC)-based modeling for systems without RAPL, or specialized readers for ARM architecture.

### *2.4. Integration with HEPscore*

To integrate energy measurement methods with the HEPscore benchmark, we developed a specialized software extension that seamlessly interfaces with the existing benchmark execution flow. The integration follows the modular design principles of HEPscore, introducing minimal modifications to the core functionality while providing comprehensive energy monitoring capabilities.

The integration architecture consists of three key components:

1. **Configuration Extension**: We extended the HEPscore YAML configuration format to include a dedicated power section that allows users to:

- Enable or disable energy measurement (enable: true|false)
   - Select a preferred measurement method (prefer_method: msr|pcap|perf)
   - Enable detailed debugging information (debug: true|false)

2. **Execution Flow Integration**: Strategic code insertions at key lifecycle points in the HEPscore execution logic:
   - Energy monitoring starts before each benchmark container launches
   - Monitoring continues during benchmark execution without interfering with workload performance
   - Measurements stop after benchmark completion
   - Energy values are recorded in the benchmark results alongside performance metrics

3. **Results Processing**: The energy measurement results are:
   - Stored in the benchmark’s JSON output with per-run energy metrics
   - Aggregated to provide an overall energy consumption value for the benchmark suite
   - Made available for calculating energy efficiency metrics (HEPscore/Watt)

The integration with HEPscore was implemented while maintaining the existing framework architecture without disrupting core functionality. The integration required modifications to the main HEPscore execution logic to start and stop energy measurements at appropriate points in the benchmark lifecycle.

### *2.5. Experimental Methodology*

To validate the accuracy of software methods for measuring energy consumption, we conducted a series of experiments comparing RAPL indicators (software solution) with PZEM (external meter). The experimental methodology included running five typical HEPscore workloads from the HEPscore framework version 1.5.1.dev9.

The benchmarks used in our experiments represent a diverse set of high-energy physics computing tasks with specific configurations:

- atlas-gen-bmk (v2.1): Event generation using one thread with 200 events
- atlas-kv-bmk (ci2.0): GEANT4 simulation with one thread, one copy, and three events
- belle2-gen-sim-reco-ma-bmk (v2.0): Generation-simulation-reconstruction with one thread and 50 events
- cms-reco-bmk (v2.1): Reconstruction tasks using four threads and 50 events
- lhcb-sim-run3-ma-bm (v1.0): Simulation with one thread and 10 events

All benchmarks were executed using their standard Docker container images on an Intel Core i7-8565U processor (four cores/eight threads) running at 1.80 GHz base frequency with dynamic frequency scaling enabled, and 16 GB DDR4 RAM. The system was running Ubuntu 20.04 LTS with kernel 5.15.0-139-generic.

Simultaneous measurement of energy consumption was performed using the external PZEM meter and the RAPL-based software solution for all experiments. For each workload, 15 repeated measurements were conducted to ensure the statistical reliability of the results. We use median values for energy and power metrics as the primary statistics. This approach provides more robust results by reducing the impact of outliers that can occur during energy measurement. For each metric, we also calculated the relative standard deviation (expressed as a percentage) to quantify measurement variability across test runs.

It’s important to note that our experimental protocol executed each benchmark in a sequence of 15 consecutive runs without implementing a specific warm-up period before measurements began. Consequently, the initial run in each benchmark sequence was executed with the processor in a cold state, while subsequent runs benefited from the processor having already reached thermal equilibrium.

Statistical analysis of the obtained results included:

- Calculation of mean difference between measurement methods;
- Determination of Pearson correlation coefficient;
- Analysis of differences distribution using the Bland-Altman method;
- Calculation of relative measurement error.

The obtained data were analyzed using the Python software with pandas libraries for data processing, numpy for statistical calculations, and matplotlib for results visualization.

Our measurement methodology incorporates principles from established energy efficiency benchmarking standards, though adapted for the specific constraints of distributed HEP computing environments. We implemented a measurement approach that aligns with Level 2 quality standards from the Green500 list, which requires time-synchronized measurements covering the complete benchmark execution. While our approach does not match the highest level (Level 3) which requires the direct instrumentation of power supply lines at multiple points, it surpasses the minimum Level 1 requirements through continuous sampling rather than occasional polling. Unlike SPEC’s Server Efficiency Rating Tool (SERT) which measures at calibrated load levels across multiple subsystems, our implementation focuses specifically on realistic HEP workloads, prioritizing practical deployment across the WLCG infrastructure over laboratory-grade measurement precision.

## 3. Results

This section presents the experimental findings from our research on software-based energy measurement methods for HEPscore benchmarks. We provide a detailed analysis of the measurement techniques and their validation against external hardware measurements and a statistical assessment of their reliability:

### *3.1. Evaluation of RAPL-Based Energy Measurement Methods*

Three RAPL interface access methods were tested: MSR, Powercap, and Perf. All methods provided identical measurements as they access the same underlying hardware counters. The key differences between these methods lie in the required privileges:

- The MSR method requires root access;
- The Powercap method works with regular user privileges on properly configured systems;
- The Perf method works with regular user privileges under certain system configurations;

Testing confirmed that both the Powercap and Perf methods successfully operate without administrative privileges, making them suitable for deployment in grid environments with limited user permissions. The automatic detection mechanism correctly identified available measurement interfaces in all test cases, selecting the most appropriate method based on system configuration.

### *3.2. Comparison of RAPL and PZEM-004 Measurements*

To validate the accuracy of RAPL measurements, we conducted comparative measurements with the external PZEM-004 m. Table 2 presents the energy consumption measurements from both methods for five HEPscore workloads.

Regarding RAPL accuracy on our test system, our validation confirms that RAPL provides consistent and reliable measurements for the Intel Core i7-8565U processor specifically under HEP workloads. The strong linear correlation between RAPL and external PZEM measurements indicates that the observed differences are attributable to measurement scope (component vs. system-level) rather than RAPL implementation issues. However, this validation applies only to our specific workloads and hardware configuration; additional validation would be required for other processor models and computing scenarios.

**Table 2.** Comparison of Energy Consumption Measurements from PZEM and RAPL.

| Workload | PZEM (J) | RAPL (J) | Difference (%) | PZEM/RAPL Ratio | Duration (s) |
| --- | --- | --- | --- | --- | --- |
| atlas-gen-bmk | 25,417.88 | 17,845.79 | 42.43 | 1.4251 | 929.00 |
| atlas-kv-bmk | 2276.70 | 1809.52 | 25.82 | 1.2702 | 89.65 |
| belle2-gen-sim-reco-ma-bmk | 14,236.29 | 10,078.43 | 41.26 | 1.4129 | 535.88 |
| cms-reco-bmk | 24,488.32 | 17,326.06 | 41.34 | 1.4181 | 963.13 |
| lhcb-sim-run3-ma-bm | 22,251.19 | 16,047.17 | 38.66 | 1.3877 | 1039.33 |

Statistical analysis of the measurement differences (Table 3) shows a strong correlation between PZEM and RAPL data, confirming the reliability of RAPL for relative energy consumption measurements.

**Table 3.** Statistical Analysis of Differences Between PZEM and RAPL Measurements.

| Statistical Indicator | Value |
| --- | --- |
| Mean difference between PZEM and RAPL | 5211.26 J |
| Standard deviation of difference | 2687.51 J |
| Pearson correlation coefficient | 0.9997 |
| $p$-value | 0.00 |
| Mean relative error | 38.29% |

The Pearson correlation coefficient ($r = 0.9997$) indicates an extremely strong linear relationship between RAPL and PZEM measurements. Regression analysis established the following equation describing the relationship between these measurements:

$$\text{PZEM} = 1.4266 \times \text{RAPL} - 248.20, \tag{1}$$

where PZEM represents total system energy consumption in Joules and RAPL represents processor and memory energy consumption in Joules.

It is important to note that the significant differences between PZEM and RAPL measurements (up to 42.51% in Table 2) are expected and reflect the fundamental difference in measurement scope rather than measurement error. The RAPL interface specifically measures the energy consumption of CPU and memory components, while PZEM captures the entire system's consumption, including power supply inefficiency, cooling, disk activity, and other peripheral components. The regression equation is not intended for precise power modeling but rather demonstrates the strong linear correlation between these measurement methods.

The small negative intercept (−248.20 J) is a statistical artifact arising from the regression analysis and represents less than 5% of the average measurement, which is within the expected statistical variation. In practical terms, this offset has a negligible impact on comparative analysis between different workloads or systems, which is the primary application of our energy measurement methodology. For absolute power consumption values, additional calibration specific to each hardware configuration would be required, but for the intended use case of comparing energy efficiency across workloads and systems, the strong correlation coefficient confirms the validity of the RAPL-based approach.

As shown in Table 4, power measurements (derived by dividing energy by runtime duration) demonstrate consistent ratios between PZEM and RAPL across most workloads, with median values used to minimize the effect of outliers. The relative standard deviations indicate good measurement stability for most benchmarks, with atlas-gen-bmk showing particularly consistent measurements (±1.51% for PZEM and ±1.31% for RAPL). The cms-reco-bmk workload exhibits higher variability (±16.66% for PZEM and ±16.83% for RAPL), likely due to its more complex execution profile with multiple threads. The consistent PZEM/RAPL ratios in the power domain further validate the use of RAPL as a reliable indicator of relative energy efficiency across workloads.

**Table 4.** Comparison of Power Consumption Measurements from PZEM and RAPL Workload.

| Workload | PZEM (W) | RAPL (W) | Difference (%) | PZEM/RAPL Ratio |
| --- | --- | --- | --- | --- |
| atlas-gen-bmk | 27.43 (±1.51%) | 19.25 (±1.31%) | 42.51 | 1.4251 |
| atlas-kv-bmk | 25.69 (±5.34%) | 20.22 (±4.68%) | 27.00 | 1.2702 |
| belle2-gen-sim-reco-ma-bmk | 26.97 (±6.32%) | 19.09 (±6.03%) | 41.53 | 1.4129 |
| cms-reco-bmk | 26.63 (±16.66%) | 18.78 (±16.83%) | 41.61 | 1.4181 |
| lhcb-sim-run3-ma-bm | 21.66 (±6.42%) | 15.61 (±6.32%) | 38.82 | 1.3877 |

### *3.3. Analysis of Measurement Consistency*

Figure 3 illustrates the correlation between PZEM and RAPL measurements across all benchmark runs. The linear relationship is evident, confirming that RAPL provides consistent relative measurements despite the absolute differences in values.

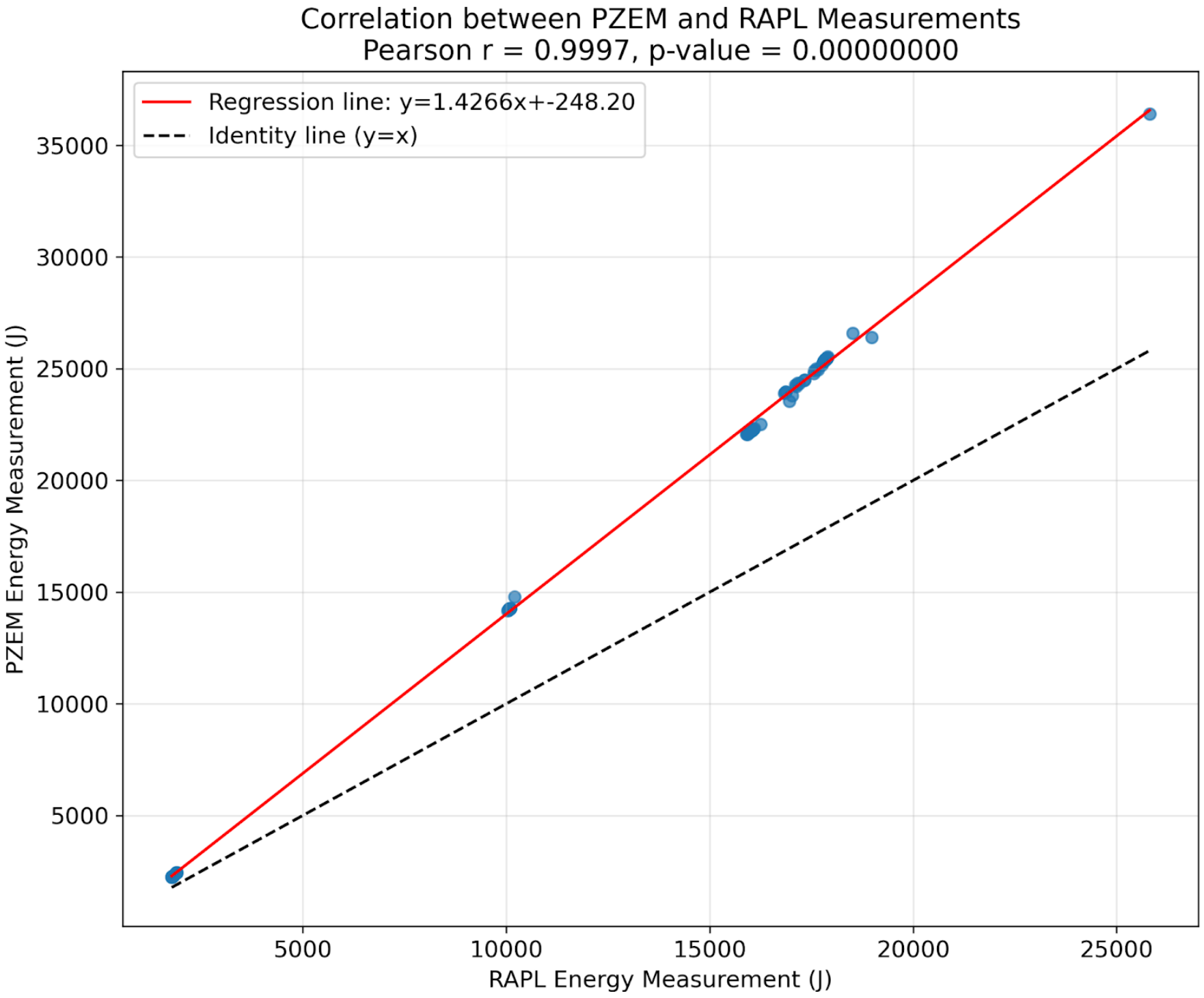

**Figure 3.** Correlation between PZEM and RAPL measurements.

To evaluate the systematic differences between measurement methods, we constructed a Bland–Altman plot (Figure 4). Most data points fall between the upper limit of agreement (10,478 J) and lower limit (−56 J), with the majority positioned above the mean difference of 5211.25 J. This pattern indicates a systematic difference between PZEM and RAPL measurements.

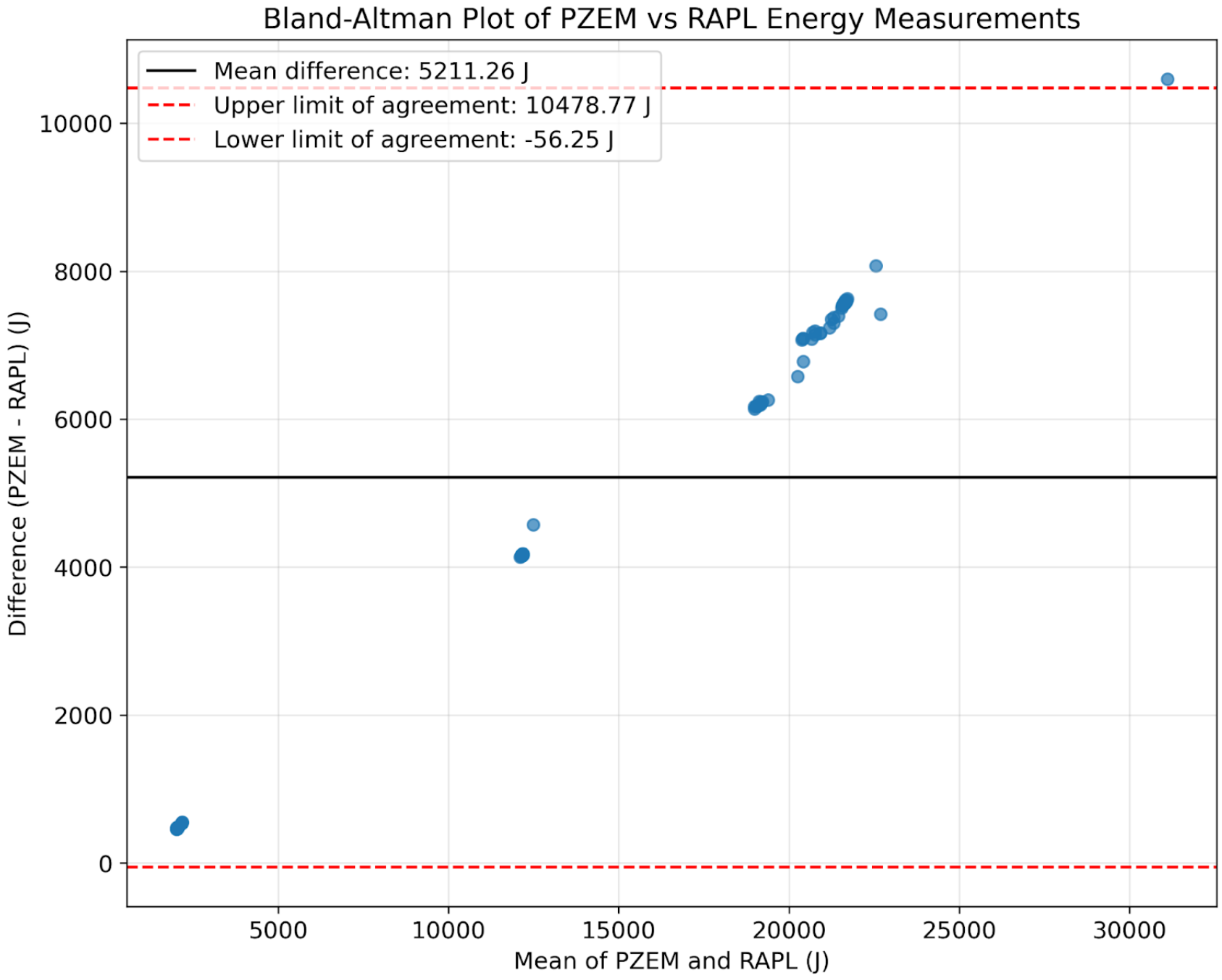

**Figure 4.** Bland-Altman plot comparing measurement methods.

Analysis of the PZEM/RAPL ratio for different workloads (Figure 5) shows remarkable consistency across most benchmarks, with ratios clustering around 1.4. One exception is the atlas-kv-bmk workload, which exhibits a lower ratio of approximately 1.27.

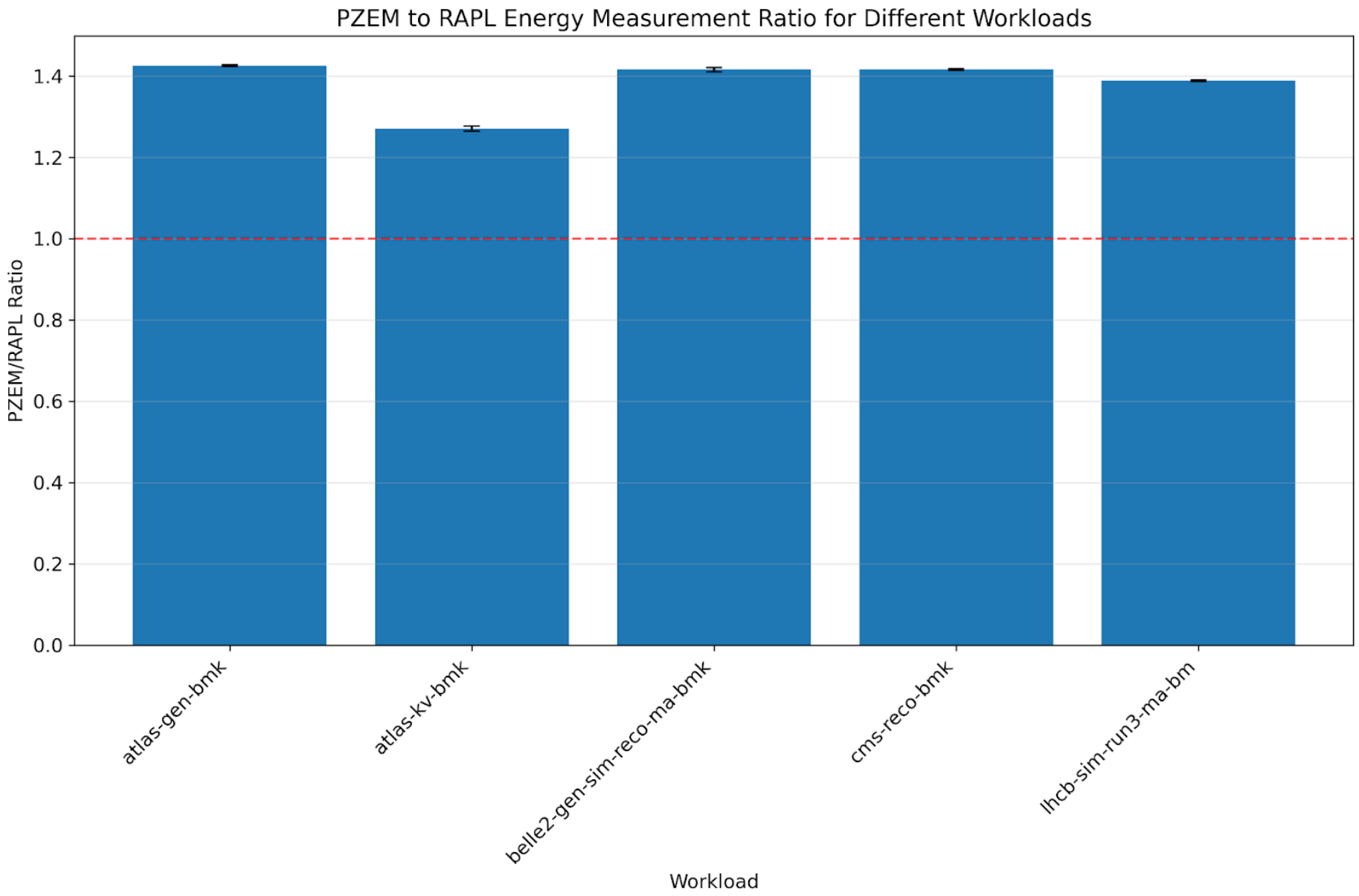

**Figure 5.** PZEM/RAPL ratio for different workloads.

For the atlas-gen-bmk benchmark, we analyzed the time series of measurements (Figure 6). The results demonstrate stability in both measurement methods across repeated experiments. The difference between measurements (indicated by a red dashed line) remains relatively constant, further confirming the systematic nature of differences between PZEM and RAPL.

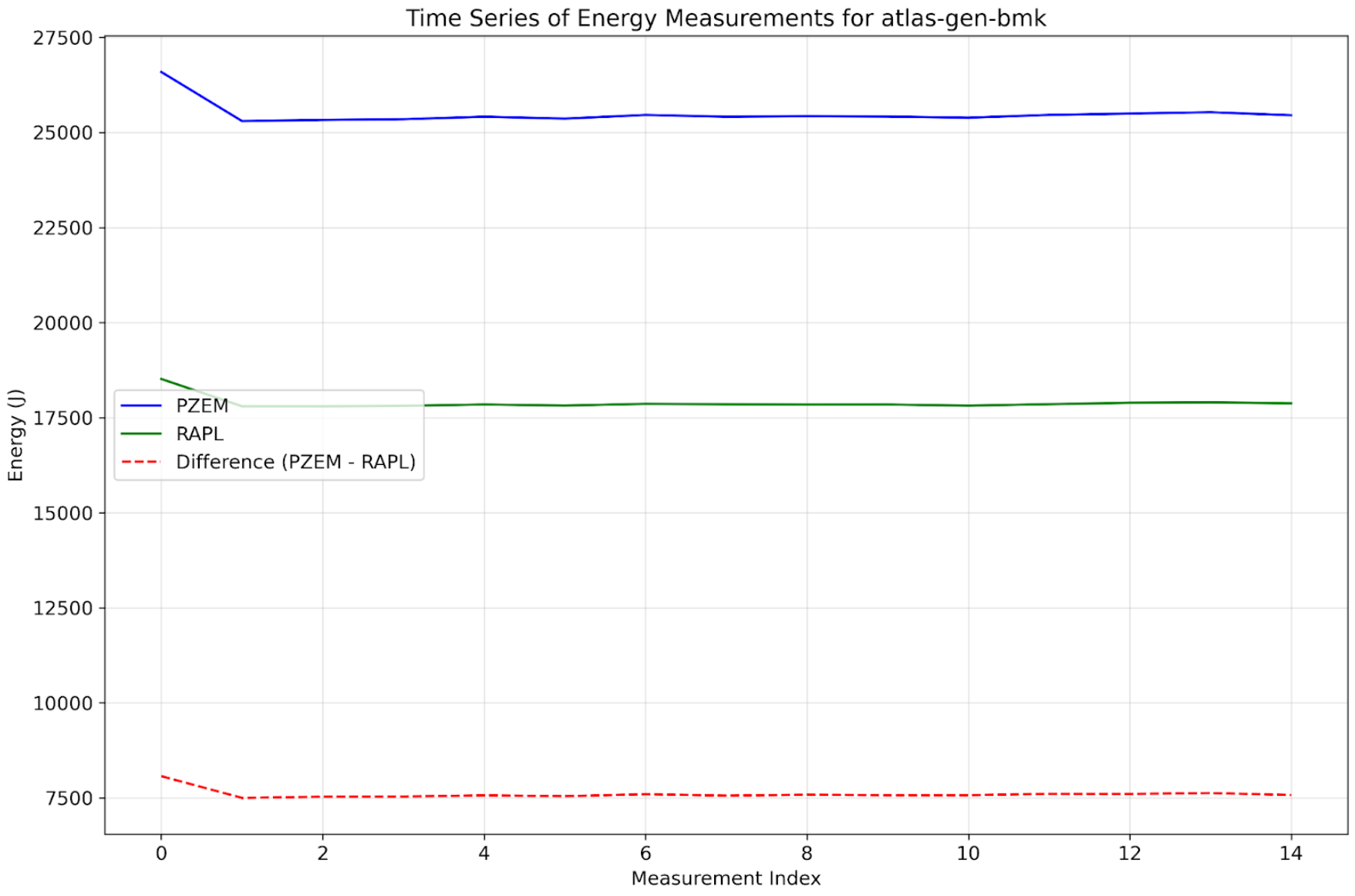

**Figure 6.** Time series of measurements for atlas-gen-bmk.

### *3.4. Implementation of Automatic Transition Algorithm*

The automatic method selection algorithm was tested on various system configurations. The algorithm successfully identified available interfaces in all test cases and selected the appropriate measurement method based on available system privileges.

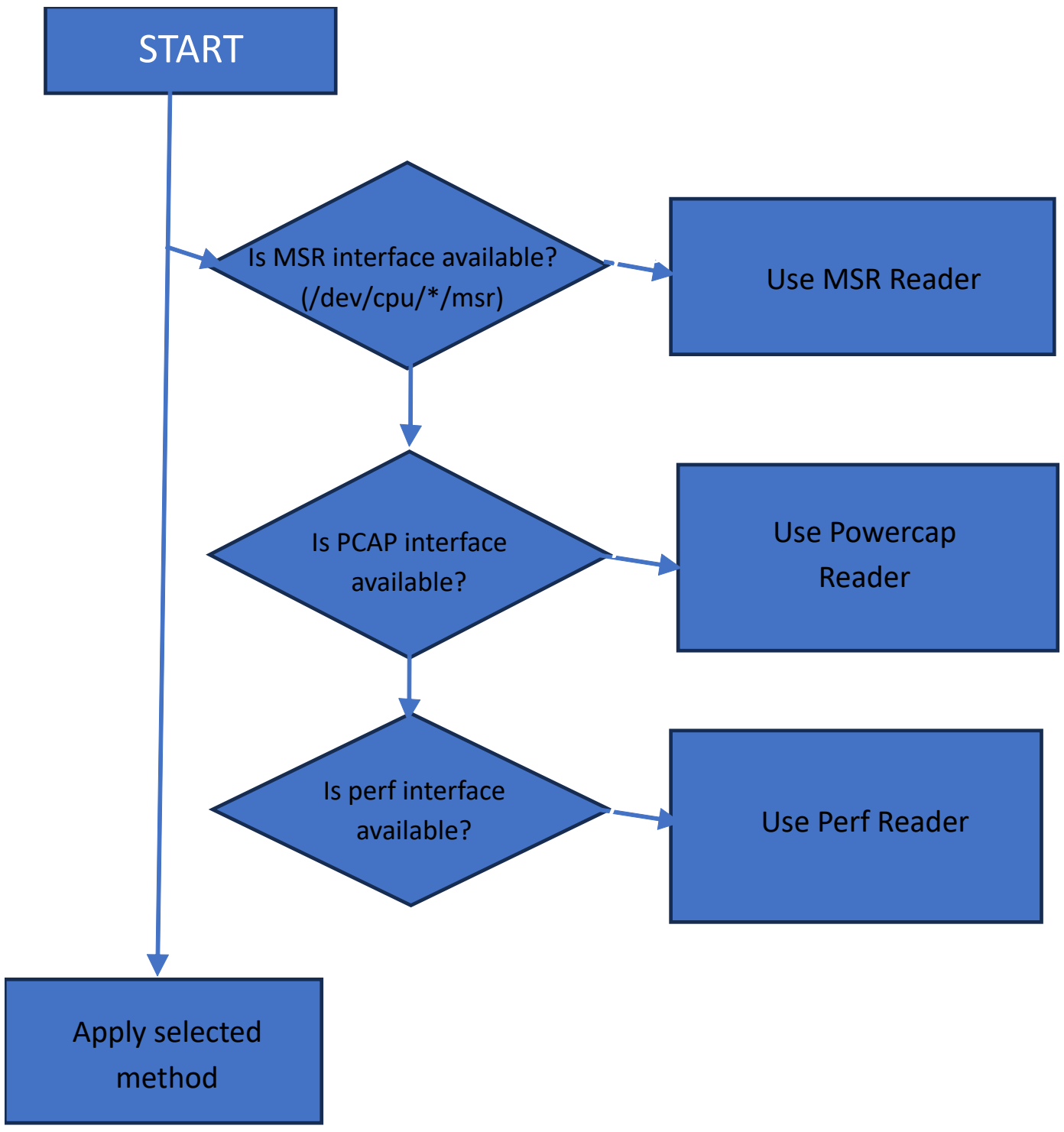

**Figure 7.** Method selection flow-chart.

The algorithm performs sequential checks in descending order of preference:

1. Checks for MSR interface availability through /msr file access;
2. If MSR is unavailable, checks for powercap interface availability;
3. If powercap is unavailable, checks for perf interface availability.

This approach ensures automatic adaptation to different user privilege levels and system configurations, enabling energy consumption measurement across diverse computing environments without manual configuration.

### *3.5. Integration with HEPscore*

The developed energy measurement module was successfully integrated into the standard HEPscore workflow without disrupting its core functionality. The integration enhances standard HEPscore reports with the following information:

- The energy consumption of each individual benchmark based on RAPL data;
- Estimated total system energy consumption based on the established conversion factors;
- Graphs and diagrams for a visual comparison of energy characteristics across systems.

The integration maintains compatibility with existing scripts and processes, seamlessly adding energy monitoring capabilities to the standard benchmarking process. This approach allows HEPscore users to obtain energy efficiency information alongside performance data, which is crucial for optimizing hardware configuration choices for the WLCG infrastructure.

The energy measurement data collected by our implementation can be seamlessly incorporated into existing HEPscore reporting systems. For example, the standard HEPiX benchmarking visualization portal currently displays comprehensive benchmark results including CPU specifications, performance scores, and system configurations [15]. Our implementation enables the addition of energy-related columns to these reports, such as average power consumption (W), total energy consumption (J), and energy efficiency metrics (HEPscore/Watt). This allows organizations to make data-driven decisions that consider both performance and energy efficiency when evaluating computing resources for HEP workloads. The actual visualization methods are external to our implementation, which focuses on reliable data collection and storage in standard formats that can be consumed by various reporting tools and interfaces already used within the WLCG community.

# 4. Discussion

The development of a novel user-level energy measurement capability integrated into HEPscore addresses a critical gap in energy efficiency assessment across heterogeneous computing infrastructures. Our findings demonstrate significant correlations between RAPL-based software measurements and external PZEM-004 hardware measurements ($r = 0.9997$, $p < 0.001$), validating the reliability of the developed approach for tracking relative changes in system energy consumption during HEP workload execution.

The correlation between RAPL and PZEM-004 measurements confirms the viability of software-based methods for energy consumption monitoring in HEP benchmarking. As shown in Table 2, the ratio between PZEM and RAPL measurements maintains relative stability (approximately 1.4) across most tested benchmarks, enabling the application of a conversion factor for estimating total system energy consumption. This stability is particularly important for WLCG environments where direct hardware measurements may not be feasible.

The observed difference between PZEM and RAPL measurements (Figures 3 and 5) is expected and can be attributed to the fundamental difference in measurement scope. RAPL measures the energy consumption of the processor and memory subsystems only, whereas PZEM accounts for total system energy consumption including auxiliary components such as storage devices, network interfaces, and power supply inefficiency. The regression equation established in our results quantifies this relationship, providing a basis for estimating total system energy from RAPL measurements.

Our implementation differs substantially from previous approaches to energy measurement in HEP computing environments. The methodology described by Menéndez Borge [9] relies on IPMItools and requires administrative privileges, which presents a fundamental barrier to deployment across the WLCG infrastructure. As explicitly noted in the HEP Benchmark Suite documentation: “due to the permissions needed for ipmitools, power measurements cannot be automatically performed on the grid” [2].

Unlike the approach presented by Simili et al. [4], which employs measurement methods optimized for controlled research environments, our solution implements an automatic selection algorithm that adapts to diverse system configurations. This adaptability is crucial for the heterogeneous WLCG infrastructure, which encompasses various hardware platforms, operating systems, and security constraints.

The integration directly into the HEPscore application aligns with the HEP Benchmark Suite’s design principles of simplicity and portability [1]. By eliminating the requirement for external hardware or administrative privileges, our implementation enables widespread adoption across the distributed computing infrastructure supporting high-energy physics research.

The architecture of our novel implementation offers several advantages over existing solutions:

1. User-level operation without administrative privileges, enabling deployment across grid computing environments with restricted access policies;
2. Automatic adaptation to available measurement interfaces on the target system;

3. Direct integration with HEPscore, providing energy metrics alongside performance measurements;
4. Validation against external hardware measurements to establish accuracy and reliability;
5. Compatibility with the HEP Benchmark Suite plugin system for data collection and analysis.

These features address the limitations identified in previous energy measurement approaches while maintaining compatibility with existing benchmarking workflows. The implementation supports the HEPscore/Watt metric proposed by Simili et al. [4], providing a standardized approach to quantifying energy efficiency across the WLCG infrastructure.

It is important to contextualize our approach within established energy efficiency benchmarking frameworks. While industry standards like the Green500 list and SPEC power benchmarks provide more rigorous measurement protocols, they typically require specialized hardware setups, fixed workloads, and controlled environments that are impractical for the distributed WLCG infrastructure. Our implementation prioritizes widespread applicability and integration with existing HEP-specific benchmarks, accepting some measurement precision tradeoffs for significantly broader deployment capability. We acknowledge the limitations of RAPL-based measurements identified in the recent literature, particularly for certain processor models and power regimes, but our validation against external hardware demonstrates adequate accuracy for the specific HEP workloads tested, where the strong correlation coefficient ($r = 0.9997$) indicates reliable relative measurements despite absolute differences.

Several limitations of the current implementation must be acknowledged. The primary limitation is the dependence on RAPL technology, which is predominantly available on Intel processors and some AMD processors. While our implementation includes fallback mechanisms for systems without RAPL support, the accuracy of these alternative methods may vary.

The conversion factor between RAPL and total system energy consumption may differ across hardware configurations, particularly for systems with significantly different component distributions (e.g., storage-intensive versus compute-intensive servers). Additional validation across diverse hardware platforms is necessary to establish the stability of this relationship.

Environmental factors such as ambient temperature, cross-core thermal exchange, and system power management settings can influence measurement accuracy, as noted by Alqurashi and Al-Hashimi [10]. While our methodology accounts for some of these factors, complete isolation from environmental variables is not possible in production environments.

While our RAPL-based approach provides an accessible solution for energy measurement, several limitations should be acknowledged. RAPL only covers CPU and memory subsystems, omitting other significant energy consumers such as storage devices and power supply inefficiency. Additionally, its availability is restricted to Intel and some AMD processors. For users without external calibration equipment, we plan to implement several improvements: (1) integration with IPMI/PECI interfaces available on many server platforms to provide whole-system measurements that complement RAPL data; (2) the development of a self-calibration protocol using synthetic workloads to establish system-specific conversion factors between component and total consumption; and (3) the creation of a hardware-specific calibration database where users can apply approximate correction factors based on similar system configurations. These enhancements will improve energy measurement accuracy across diverse WLCG hardware without requiring external measurement equipment.

The accuracy of RAPL measurements compared to external physical measurements has been questioned in some research. Fahad et al. [11] reported average errors between RAPL and external power meters ranging from 8% to 73% depending on the workload. However, our validation shows substantially better correlation for HEP workloads, suggesting that the nature of these applications may lead to more consistent energy consumption patterns.

It is important to note that a methodological limitation in our approach involves processor power management behavior and its impact on measurement consistency. Our Intel Core i7-8565U operates with a 200 W long-term power limit (PL1) and a 28-s time window, creating a dual-phase power profile that affects energy consumption patterns. As evident in Figure 6 and our raw data, the first run in each benchmark sequence typically shows elevated energy consumption (approximately 4.7% higher for atlas-gen-bmk) as the processor transitions from its initial short-term power limit phase to thermal equilibrium. This variability is particularly pronounced in shorter benchmarks like atlas-kv-bmk, where the transition phase represents a larger proportion of total runtime. Our implementation currently does not pre-heat processors nor automatically remove measurements affected by power limit transitions, which introduces measurement inconsistency. While our use of median values rather than arithmetic means helps mitigate these effects statistically, a more rigorous approach would involve implementing a standardized warm-up procedure before measurement, explicitly monitoring processor frequency states, and either discarding the initial transitional measurements or analyzing short and long-term power phases separately. This refinement would be particularly valuable for scenarios with dynamic frequency scaling, where power limit transitions can introduce higher error margins in energy efficiency assessments.

This research establishes a foundation for several future developments in energy-efficient computing for high-energy physics:

1. The extension of support to additional processor architectures, particularly ARM-based systems which have demonstrated superior energy efficiency for HEP workloads [3,4];
2. Integration with performance monitoring counter (PMC) based energy models for systems without direct hardware energy measurement interfaces;
3. The development of dynamic energy optimization techniques based on real-time energy consumption monitoring;

These directions align with the growing emphasis on sustainability in scientific computing infrastructures and support the WLCG community’s need for comprehensive resource planning that incorporates both performance and energy efficiency metrics.

The implementation of our novel user-level energy measurement capability in HEPscore represents a significant advancement in the assessment of energy efficiency across the distributed computing infrastructure supporting high-energy physics research. By removing barriers to energy measurement, this work enables the WLCG community to incorporate energy consumption as a standard metric in resource planning, hardware procurement, and operational optimization decisions.

**Author Contributions:** Conceptualization, T.V.P. and N.D.P.; Methodology, T.V.P. and N.D.P.; Software, N.D.P.; Validation, N.D.P.; Formal analysis, T.V.P.; Investigation, N.D.P.; Resources, T.V.P. and N.D.P.; Data curation, N.D.P.; Writing – original draft, N.D.P.; Writing – review & editing, T.V.P.; Visualization, N.D.P.; Supervision, T.V.P.; Project administration, T.V.P. All authors have read and agreed to the published version of the manuscript.

**Funding:**

**Institutional Review Board Statement:**

**Informed Consent Statement:**

**Data Availability Statement:** The original contributions presented in this study are included in the article. Further inquiries can be directed to the corresponding author.

**Conflicts of Interest:**

## Abbreviations

The following abbreviations are used in this manuscript:

| | |
|---|---|
| RAPL | Running Average Power Limit |
| IPMI | Intelligent Platform Management Interface |
| HEP | High Energy Physics |
| LHC | The Large Hadron Collider |